\documentclass[aps,prb,twocolumn,amsmath,amssymb,superscriptaddress]{revtex4-2}
\usepackage[utf8]{inputenc}
\usepackage[english]{babel}
\usepackage{graphicx}
\usepackage{xcolor}
\usepackage{lineno}
\modulolinenumbers[5]

\begin{document}

\title{Terahertz second harmonic generation by transient thermoelectric currents in centrosymmetric Cd$_3$As$_2$}

\author{Semyon~Germanskiy}
\author{Chris~Reinhoffer}
\affiliation{Institute of Physics II, University of Cologne, 50937 Cologne, Germany}

\author{Sergey~Kovalev}
\affiliation{Department of Physics, TU Dortmund University, 44227 Dortmund, Germany}
\affiliation{Institute of Radiation Physics, Helmholtz-Zentrum Dresden-Rossendorf, 01328 Dresden, Germany}

\author{Jan-Christoph~Deinert}
\author{Nilesh~Awari}
\author{Min~Chen}
\author{Igor~Ilyakov}
\author{Thales~V.~A.~G.~de~Oliveira}
\author{Alexey~Ponomaryov}
\affiliation{Institute of Radiation Physics, Helmholtz-Zentrum Dresden-Rossendorf, 01328 Dresden, Germany}

\author{Yunkun~Yang}
\affiliation{State Key Laboratory of Surface Physics and Department of Physics, Fudan University, Shanghai, China}
\affiliation{Shanghai Qi Zhi Institute, No. 701 Yunjin Road, Xuhui District, Shanghai, 200232, China}
\affiliation{Beijing Academy of Quantum Information Sciences, Beijing 100193, China}

\author{Faxian~Xiu}
\affiliation{State Key Laboratory of Surface Physics and Department of Physics, Fudan University, Shanghai, China}
\affiliation{Shanghai Qi Zhi Institute, No. 701 Yunjin Road, Xuhui District, Shanghai, 200232, China}

\author{Changqing~Zhu}
\author{Patrick~Pilch}
\author{Anneke~Reinold}
\affiliation{Department of Physics, TU Dortmund University, 44227 Dortmund, Germany}

\author{Evgeny~A.~Mashkovich}
\email{mashkovich@ph2.uni-koeln.de}
\author{Paul~H.~M.~van~Loosdrecht}
\email{pvl@ph2.uni-koeln.de}
\affiliation{Institute of Physics II, University of Cologne, 50937 Cologne, Germany} 
\date{\today}

\begin{abstract}
 
   {The symmetry of a material is unequivocally linked to its nonlinear optical properties, leading, for instance, to the absence of  second-harmonic generation in fully centrosymmetric media. This symmetry can be broken by introducing a thickness gradient in centrosymmetric thin films, allowing for a nonzero second-order nonlinear response. Here, we demonstrate this experimentally in the terahertz range for a \(\text{Cd}_{3}\text{As}_{2}\) thin film. The observed terahertz second-harmonic signal originates from the thermoelectric Seebeck effect induced by thickness variations. Measurements performed in an applied magnetic field further reveal that the transverse Nernst effect significantly contributes to the second harmonic response. The observations can be understood in the framework of a simple model that accounts for the film thickness variations, together with its thermoelectric and thermomagnetic properties.}
    
\end{abstract}

\maketitle
\section*{Introduction}

Over 60 years ago, the phenomenon of nonlinear frequency conversion was first observed through second harmonic generation (SHG) of visible light in crystalline quartz \cite{frankenGenerationOpticalHarmonics1961}. Since then, nonlinear frequency conversion experiments have become versatile tools to  study a variety of physical phenomena, including phase transitions \cite{ayoubFerroelectricDomainDiagnostics2017,soriaSecondHarmonicGeneration2002,taylorElectronicPhaseTransition2018,wangTemperaturedependentPhaseTransition2018}, molecular aggregation structures \cite{ashwellAggregationinducedSecondharmonicGeneration1998,fujiwaraIonAssociationAggregationAnionic2006}, particle adsorption on interfaces and surfaces \cite{ganCommunicationReactionsAdsorption2011,mitchellIndoleAdsorptionLipid2009,salafskyProteinAdsorptionInterfaces2000}, and much more. These techniques rely on the symmetry properties of the material, which impose selection rules on the generated harmonics. For instance, even-order harmonic generation is only allowed in materials lacking inversion symmetry \cite{shenPrinciplesNonlinearOptics2003}. Moreover, the efficiency of nonlinear processes is strongly dependent on the intensity of the laser source. Whereas in the optical and mid-infrared range modern laser sources have provided access to nonlinear spectroscopy for decades, allowing detection of harmonics as high as the tenth order \cite{Goulielmakis2022}, terahertz (THz) range harmonic generation in the time domain arose more recently \cite{Schubert2014, hafezExtremelyEfficientTerahertz2018, kovalevNonperturbativeTerahertzHighharmonic2020,Lee2020, tielrooijMilliwattTerahertzHarmonic2022}.

The THz range can loosely be defined as the low photon energy spectrum between 0.1~and~10~THz~(0.4~-~40~meV), covering a plethora of, often collective, eigenmode excitations in materials. These include magnons in magnetic systems \cite{Baierl2016}, amplitude or phase modes in charge density wave materials \cite{Porer2014}, Goldstone and Higgs modes in superconductors \cite{Shimano2020}, and phonon modes.
In noncentrosymmetric systems, in which the bulk crystal symmetry allows for SHG, examples of THz-second harmonic generation (THz-SHG) are readily found, e.g. \cite{Ilyakov2023, Schubert2014, Mayer1986}. Not surprisingly, THz-SHG in centrosymmetric materials is relatively rare since this requires an additional symmetry breaking such as for instance an interface between two media which leads to surface second harmonic generation \cite{Guidotti1986} or special symmetry breaking realized in the metamaterial structures \cite{Meza2019}.
Two examples of THz-SHG making use of centrosymmetric media are the observation of SHG from the topological insulator Bi$_2$Se$_3$ attributed to the presence of Dirac surface states~\cite{Stensberg2024}, and nonstationary THz-SHG generation originating from a strongly perturbed  superconducting state in Nb$_3$Sn \cite{vaswaniTerahertzSecondHarmonicGeneration2020}.

\begin{figure*}[t!]
    \centering
    \includegraphics[width=1\textwidth]{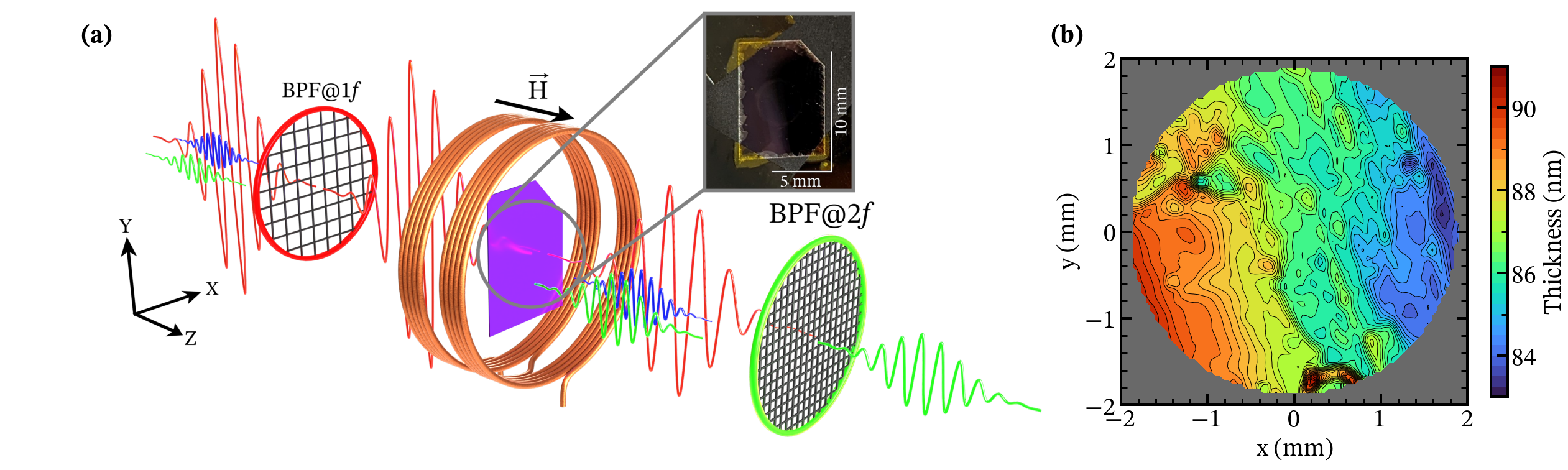}
    \caption{\textbf{(a)} Sketch of the experimental setup for THz-SHG.
        A quarter wave plate (not shown) is used to control the incoming THz
        polarization. {The THz beam size is 1.6\,mm and was directly measured with a pyrocamera.} Inset: a photo of the \(\text{Cd}_{3}\text{As}_{2}\) thin film in an optical holder.
        \textbf{(b)} Optical absorption derived thickness map of the thin film used in the THz-SHG experiments.}\label{setup}
\end{figure*}
Optical rectification is complementary to SHG, obeying the same symmetry rules. A variety of effects have been reported to contribute to rectification processes, including photogalvanic~\cite{Stensberg2024}, spin-galvanic~\cite{Ganichev2002}, photo-Dember~\cite{Liu2015}, photon-drag~\cite{Maysonnave2014,acsphotonics.5c02677}, and Seebeck effects~\cite{Ilyakov2023,takahashiTerahertzRadiationUltrafast2014, luUltrafastPhotothermoelectricEffect2022}. Their contributions are strongly affected by the experimental configuration and specific transport properties. The photon-drag effect is most pronounced for an oblique incidence geometry. The spin-galvanic effect requires an unequal spin distribution in a material, while the photogalvanic and photo-Dember effects rely on significant differences in population and mobility of the different types of charge carriers, respectively.

The Dirac semimetal \(\text{Cd}_{3}\text{As}_{2}\) has attracted a lot of attention over the past years owing to the presence of a bulk Dirac cone  making it a 3D analog of graphene \cite{crassee3DDiracSemimetal2018,Liu2014}. The material demonstrates efficient odd high harmonic generation at terahertz frequencies, whose origin lies in the linear dispersion of the Dirac cone \cite{kovalevNonperturbativeTerahertzHighharmonic2020}.
Since the material is centrosymmetric one does not expect rectification or even-order harmonic generation in the bulk.
Nevertheless, nonlinear rectification in a thin \(\text{Cd}_{3}\text{As}_{2}\) film has been observed in a recent experiment where infrared (IR)
excitation led to THz emission through nonlinear current generation \cite{luUltrafastPhotothermoelectricEffect2022}. Since the material has relatively large Seebeck and Nernst coefficients \cite{jiaThermoelectricSignatureChiral2016}, this observation has been interpreted to result from strong thermoelectric effects combined with thickness variations of the thin film.
The presence of optical rectification strongly suggests that other second order nonlinear effects, like terahertz even-harmonic generation, can in principle be expected under similar experimental conditions.

This paper reports on the experimental observation of terahertz
second harmonic generation (THz-SHG) in a thin film of centrosymmetric
\(\text{Cd}_{3}\text{As}_{2}\).
The role of thermoelectric and thermomagnetic contributions to the THz-SHG is investigated using THz pump fluence, polarization, and external magnetic field dependent experiments. The second harmonic generation in the absence of an external magnetic field is attributed to the thermoelectric Seebeck effect. The presence of a magnetic field gives rise to a thermomagnetic contribution known as the Nernst effect.
Moreover, by utilizing electro-optical sampling to resolve the THz pulse waveform, the phase information of the THz-SHG response is extracted, shedding
light on the distinct contributions to the THz-SHG response. The extracted SHG amplitude is found to be in good agreement with a
phenomenological model which accounts for contributions from the Seebeck, Nernst, and Hall effects.
The findings are pivotal for the further development of thermoelectric and thermomagnetic THz harmonic generation as well as for the potential to use  THz-SHG as a symmetry probe.

\maketitle
\section*{Results and Discussion}
\subsection*{Seebeck contribution}
THz-SHG experiments on \(\text{Cd}_{3}\text{As}_{2}\) have been conducted at the TELBE facility (Helmholtz-Zentrum Dresden-Rossendorf), using an undulator radiation with a fundamental frequency of 0.7~THz, a repetition rate of 50 kHz, and a pulse energy of about 1.1~$\mu$J, as THz pump \cite{Green2016}. A sketch of the experimental setup is shown in Fig.~\ref{setup}(a).
Since the undulator source radiates THz waves not only at the fundamental frequency but also at higher harmonic frequencies, the THz spectrum was cleaned from parasitic high-frequency components using a pair of bandpass filters (BPF@1f) with a central frequency of~0.7 THz placed before the sample.
A second pair of 1.4~THz bandpass filters was placed after the sample (BPF@2f) to reduce contributions from the fundamental frequency and the third
harmonic (THG) at~2.1~THz, which is efficiently produced by the sample \cite{kovalevNonperturbativeTerahertzHighharmonic2020}. The well-established electro-optical sampling technique \cite{Wu1995}  using a ZnTe crystal was used for detection of the terahertz radiation. 
\begin{figure*}[t!]
    \centering
    \includegraphics{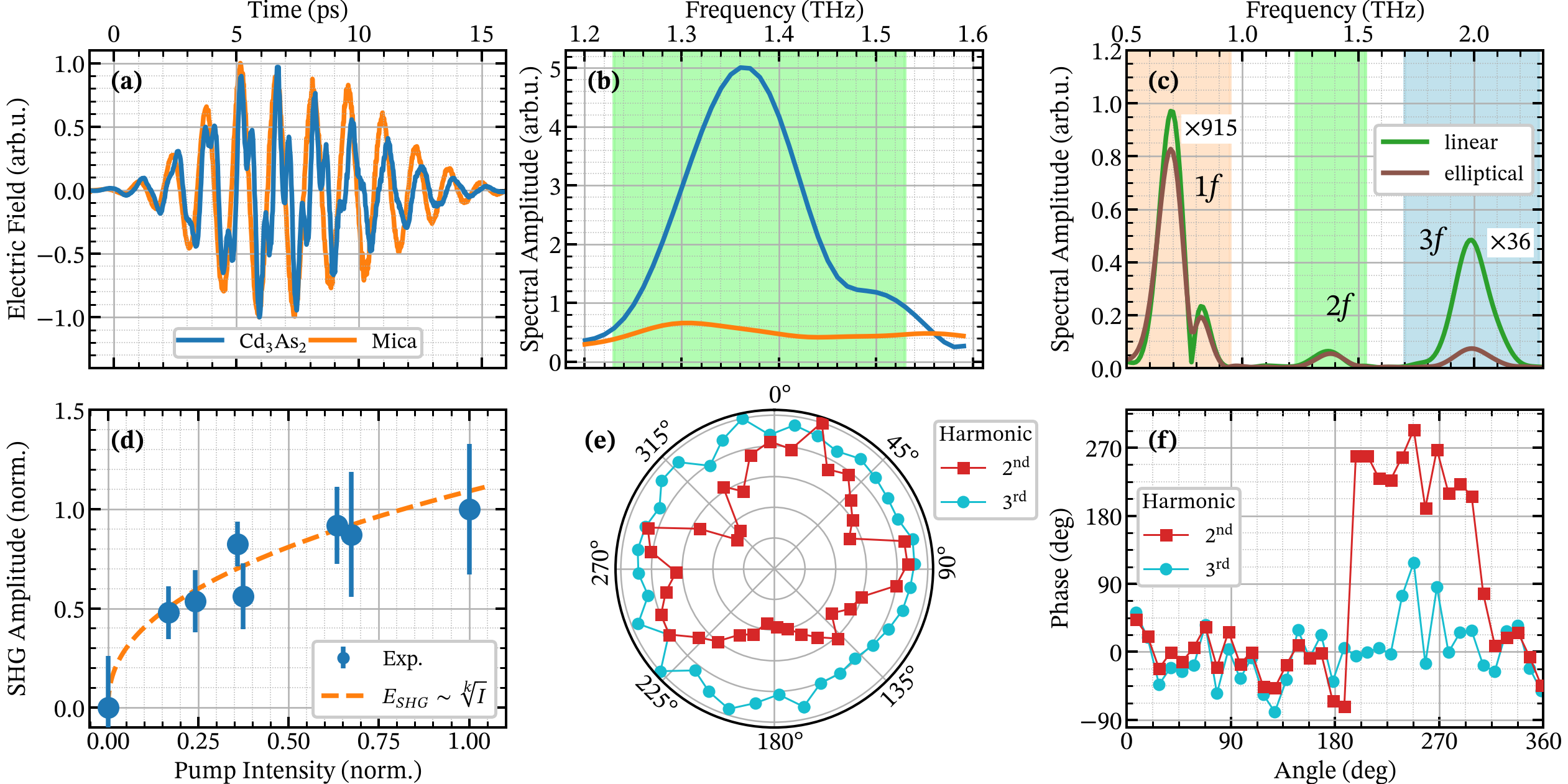}
    \caption{\textbf{(a)} Terahertz waveform measured from \(\text{Cd}_{3}\text{As}_{2}\) thin film and its substrate mica. \textbf{(b)} Corresponding Fourier spectra in a vicinity of the second harmonic frequency of the pump pulse. \textbf{(c)} The Fourier spectra for two different pump polarization states. The factors indicated at the fundamental and THG peaks account for the attenuation by two BPF@2f filters relative to the SHG~\cite{qmc_multimesh_filters}. \textbf{(d)} The experimental fluence dependence of the SHG (dots) and sublinear fit corresponding to nonperturbative SHG with \(k = 2.3 \pm 0.6\). Data points are the average of n = 3 (four highest intensities) and n = 5 (three lowest intensities) independent measurements. Error bars represent the standard deviation. \textbf{(e)} The angular dependence of the \emph{y} component of the SHG and THG amplitudes. The angles correspond to the rotation of the sample around the \emph{z} direction and relative to the \emph{y} axis. \textbf{(f)} The corresponding angular dependence of the SHG and THG phases.}\label{experimental_data}
\end{figure*}
Since the sample has thickness variations, which turn out to be crucial for the THz-SHG experiments, the thin film has been characterized using optical absorption microscopy employing a CW-laser source (473~nm, see Supplementary Methods for details), yielding the thickness variation map shown in Fig.~\ref{setup}(b). 

Figure~\ref{experimental_data}(a) presents a typical THz response  from the \(\text{Cd}_{3}\text{As}_{2}\) thin film (blue curve) using a linearly polarized THz pump, together with the response from a mica substrate (orange curve) under the same conditions.
A higher frequency component in the THz waveform of the film is clearly discerned, while it is
absent for the mica substrate. The Fourier transforms of the waveforms shown in Fig.~\ref{experimental_data}(a), show a pronounced second harmonic peak around 1.38 THz for \(\text{Cd}_{3}\text{As}_{2}\) and, as expected, the absence of any signal near this frequency region for the pure mica substrate, see  Fig.~\ref{experimental_data}(b). Changing the polarization state from linear to elliptical with an ellipticity of 0.77 affects the nonlinear THz response, as illustrated in Fig.~\ref{experimental_data}(c). The peaks labeled 1\emph{f} and 3\emph{f} are due to imperfect suppression by the BPF@2\emph{f} filters of the THz pump at the fundamental frequency and of the third harmonic generated in the sample, respectively. Whereas the amplitude of the THG peak decreases by approximately five times upon changing from linear to elliptical polarization, consistent with previous observations~\cite{germanskiyEllipticityControlTerahertz2022}, the amplitude of the second harmonic does not show change within measurement tolerance.
This strongly suggests that the underlying mechanism of the second harmonic generation significantly differs from the Dirac-cone electron-dynamics driven third harmonic generation in \(\text{Cd}_{3}\text{As}_{2}\) \cite{kovalevNonperturbativeTerahertzHighharmonic2020}.

To gain further insight into the origin of the SHG, we performed fluence-dependent measurements (Fig.~\ref{experimental_data}(d)). The SHG amplitude scales sublinearly with the pump intensity, \( E_{\text{SHG}} \propto \sqrt[k]{I} \), with \( k = 2.3 \pm 0.6 \). This unusual dependence deviates significantly from the linear scaling expected for surface SHG, which becomes allowed when inversion symmetry is broken at the surface. 

Figures~\ref{experimental_data}(e) and~\ref{experimental_data}(f) show the amplitude and phase of the SHG and THG signals as a function of the sample rotation angle. The THG amplitude is isotropic, and its phase, despite substantial fluctuations, remains close to a single mean value. In contrast, the SHG phase exhibits two distinct angular regions, 195$^\circ$--315$^\circ$ and 315$^\circ$--195$^\circ$, separated by step-like phase changes. The relative phase between the two regions is estimated to be 234$^\circ$$\pm$13$^\circ$, which is closer to a polarity reversal than to an in-phase response and is consistent with the dominant unidirectional gradient measured in Fig.~\ref{setup}(b). The SHG amplitude is clearly asymmetric, most likely owing to a complex distribution of the surface gradient (see Supplementary Note~1). Furthermore, the unequal angular extent of the two regions with opposite phase (120$^\circ$ vs.\ 240$^\circ$) may indicate an additional contribution that does not depend on the sample orientation. For example, a built-in electric field can arise at the interface between mica and Cd$_3$As$_2$ due to the difference in their work functions. Such an interface field could break inversion symmetry and contribute to the SHG response.
	
Given that the unit cell of tetragonal Cd$_3$As$_2$ satisfies \( 2a = 2b \approx c \) \cite{crassee3DDiracSemimetal2018}, the lattice can be approximately treated as pseudocubic, so the (112) surface should retain threefold symmetry. This situation is analogous to surface SHG from Si, which exhibits a clear threefold rotational pattern \cite{PhysRevLett.51.1983}. Our data indicate that, even if such a contribution is present, it does not dominate the SHG response, suggesting a nonperturbative generation mechanism distinct from conventional surface SHG.

In order to provide a qualitative description of the observed second harmonic generation process, an approach based on the photo-Seebeck effect is employed. This effect arises from a photoinduced temperature gradient in the sample $\vec{\nabla} T$, which
leads to the generation of a current given by
$\vec{J} = - \hat{\sigma} \hat{S} \vec{\nabla} T$, where $\hat{\sigma}$ and $\hat{S}$ are corresponding conductivity and Seebeck tensors, respectively. The coordinate system utilized in the analysis is illustrated in the sketch presented in Fig.~\ref{setup}(a). Tetragonal crystal lattice of \(\text{Cd}_{3}\text{As}_{2}\) \cite{crassee3DDiracSemimetal2018} with (112) crystal plane can be treated as cubic leading to isotropic in-plane behavior of $\sigma=\sigma_{xx}=\sigma_{yy}$. This is also consistent with the absence of angular dependence in THz pump absorption (see Supplementary Note 1). 

 The penetration depth at terahertz frequencies is significantly larger than the sample thickness $d(x,y)$, therefore the density of the absorbed energy at position $(x,y)$ can be calculated through the Beer--Lambert law:

\begin{equation}
    \label{E_photo}
    \mathcal{E}_{\mathit{\text{abs}}}(x,y) \propto I(x,y) \frac{1 - e^{ - \alpha d(x,y)} }{d(x,y)},
\end{equation}

\noindent
where \(I(x,y)\) represents the intensity of the incoming light and
\(\alpha\) is the absorption coefficient. For the \(\text{Cd}_{3}\text{As}_{2}\) thin film the absorption coefficient at fundamental frequency 0.7 THz is estimated to be \( \alpha \approx 9000\, \text{cm}^{-1}\) \cite{Hou2023, daiHighMobility3D2021}. The change in the electron energy density can be expressed as
\(\Delta\mathcal{E}_{\mathit{\text{el}}} = \int^{T}_{T_{i}}c(T')dT' \),
where \(c(T')\) denotes the volumetric heat capacity of the electrons, \(T_{i}\) and \(T\)
represent the electron temperature in the steady and perturbed states, respectively. The heat capacity can be modeled as \(c(T) = \gamma_{n}T^{n}\), where \(n=1\) corresponds to a typical metal  with a quadratic dispersion and \(n=3\) corresponds to a material with a linear dispersion and the Fermi level close to the Dirac point \cite{singhalUnifiedBallisticTransport2020}. Since the THz radiation is absorbed by the free electrons, the perturbed electronic temperature can be expressed as

\begin{equation}
    \label{Tfinal} 
    T(x,y) = T_{i}\sqrt[{n + 1}]{1 + \frac{\mathcal{E}_{\mathit{\text{abs}}}(x,y)}{\mathcal{E}_{\mathit{\text{el}}} (T_{i})}},
\end{equation}

\noindent
where \( \mathcal{E}_{\mathit{\text{el}}} (T_i) \) represents the energy density of the electron subsystem in the steady state. A detailed derivation is provided in the Supplementary Note 2.

To simplify calculation of temperature gradients, two limiting regimes in Eq.~\ref{Tfinal} are considered: the perturbative regime  \(\mathcal{E}_{\mathit{\text{abs}}} \ll \mathcal{E}_\mathit{\text{el}}(T_{i})\),
and the nonperturbative regime \(\mathcal{E}_{\mathit{\text{abs}}} \gg  \mathcal{E}_\mathit{\text{el}}(T_{i})\).

In the perturbative regime, the electron temperature changes only slightly from its steady state:
\begin{equation}
    \label{weak_case}
\frac{\partial}{\partial x_i} T \approx \frac{1}{n+1} \frac{T_i}{\mathcal{E}_{e l}(T_i)} \frac{\partial \mathcal{E}_\text{abs}}{\partial x_i},
\end{equation}
while in the nonperturbative one, the temperature is primarily determined by the absorbed energy:
\begin{equation}
    \label{strong_case}
    \frac{\partial}{\partial x_{i}}T \approx \frac{1}{n + 1} \sqrt[n + 1]{\frac{n + 1}{\gamma_n} \mathcal{E}_\text{abs} } \frac{1}{\mathcal{E}_\text{abs}} \frac{\partial \mathcal{E}_\text{abs}}{\partial x_i},
\end{equation}
where \(x_{i} = \left\{ x,y \right\}\) and the gradient of the absorbed photoenergy is given by
\begin{multline}
	\label{gradE}
	\frac{\partial}{\partial x_{i}}\mathcal{E}_{\text{abs}}(x,y) \propto \frac{\partial I(x,y)}{\partial x_{i}}\frac{1 - e^{ - \alpha d(x,y)}}{d(x,y)} \\
	+ I(x,y) \left( \alpha e^{-\alpha d(x, y)} - \frac{1 - e^{-\alpha d(x, y)}}{d(x, y)} \right) \frac{1}{d(x,y)} \frac{\partial d}{\partial x_{i}}
\end{multline}

The first term in Eq.~\ref{gradE} accounts for the inhomogeneous pump profile, while the second term represents the contribution from the film thickness gradient. If no thickness gradient is present, the generation of a nonzero thermoelectric current is anticipated if the pump beam is incident near the edges of the sample, as demonstrated in \cite{takahashiTerahertzRadiationUltrafast2014} or when intensity profile does not show polar symmetry. Both terms are strongly dependent on absorption. In the case of weak absorption, the first term is proportional to \((\alpha \cdot d)\), whereas the second term scales as \((\alpha \cdot d)^2\). This behavior accounts for the low efficiency of second-harmonic generation observed in the experiment. The energy conversion efficiency is estimated to be of the order of $10^{-11}$--$10^{-9}$ (see Supplementary Note~5 for details).

To evaluate the difference in excitation efficiency in THz and IR ranges, we compare the resulting temperature gradients with the results of Ref.~\cite{luUltrafastPhotothermoelectricEffect2022}. Estimations based on~Eqs.~\ref{weak_case} and~\ref{strong_case} yield a ratio of $\partial T/\partial x_i\text{ (this work) to } \partial T/\partial x_i$ (Ref.~\cite{luUltrafastPhotothermoelectricEffect2022}) of approximately 0.05, regardless of whether perturbative or nonperturbative mechanisms are considered. Details of these estimations are provided in Supplementary Note 3. The first possible cause for such a large difference may lie in the thickness dependence of the Seebeck coefficient~\cite{adma.202311644}, comparing our 90 nm film to the 50 nm film in Ref.~\cite{luUltrafastPhotothermoelectricEffect2022}. Unfortunately, the aforementioned work does not provide a phenomenological model for the thickness-dependent Seebeck effect or a substantial amount of experimental data covering this range, leaving this question open for further investigation. A second potential reason is the significant difference in the energy of the absorbed photons. In the case of IR pumping, a substantial amount of energy is consumed by interband transitions (transferring electrons to the conduction band), leading to a significant increase in carrier concentration~\cite{PhysRevB.95.024303}. In contrast, for THz pumping, the number of carriers remains constant, and the energy is transferred directly to the kinetic energy of the existing electron gas. This discrepancy in electron dynamics under IR and THz pumping has been previously discussed in~\cite{10.1063/5.0017778,PhysRevB.101.020413,PhysRevX.11.041055}. Furthermore, the dynamic increase in carrier concentration ($n_{c}$) during IR pumping may inherently reduce the Seebeck coefficient itself, as it scales as $1/\sqrt[3]{n_{c}}$ with carrier concentration~\cite{ashcroft1976solid}.

By considering a monochromatic light source, where \(I(x,y,t) = I_{0}g(x,y)\cos^{2}\omega t\) with frequency
\(\omega\), intensity \(I_{0}\) and a spatial profile \(g(x,y)\), and substituting Eq.~\ref{gradE} into Eqs.~\ref{weak_case} and \ref{strong_case} one finds for the perturbative and nonperturbative regimes:
\begin{subequations}
    \label{fl_time_dep}
    \begin{eqnarray}
        \frac{\partial}{\partial x_{i}} T(t) & \propto & I_{0}\cos^{2}\omega t, \label{fl_time_dep_a}
        \\
        \frac{\partial}{\partial x_{i}} T(t) & \propto & \sqrt[{n + 1}]{I_{0}\cos^{2}\omega t}. \label{fl_time_dep_b}
    \end{eqnarray}
\end{subequations}

In both limit cases, the current induced by the temperature gradient has two components: a rectified DC component and a periodic component at \(2\omega\). The former is not observable in free space emission experiments, while the latter emits THz radiation $\vec{E} \propto \frac{\partial }{\partial t} \vec{J}(t)$ at double the pump frequency. The dependence of efficiency of this second harmonic generation on the pump intensity depends crucially on the value of $n$. A fit to the experimental data yields a value of \( n = 1.3 \pm 0.6\). This implies that the specific heat is nearly linear in temperature, which originates from the relatively high Fermi level \(\sim 120\) meV of the material  \cite{kovalevNonperturbativeTerahertzHighharmonic2020} (see Supplementary Note 4).

The transient thermoelectric model requires the electronic thermalization to be faster than the variation of the THz driving field (period $\sim 1.4$~ps). In Cd$_3$As$_2$, internal electronic thermalization occurs within $\sim 10$~fs~\cite{kovalevNonperturbativeTerahertzHighharmonic2020}, so the electron gas establishes a local quasi-equilibrium temperature on a sub-cycle timescale. The electron--phonon cooling time of 2--5~ps~\cite{PhysRevB.95.024303,Weber.Apl.2015} is shorter than the THz pulse duration ($\sim 10$~ps). The electron temperature therefore rises within the first few picoseconds to a quasi-steady level set by the balance of heating and cooling, superimposed with a modulation at the second-harmonic frequency. In this idealized isotropic picture, the second-harmonic modulation vanishes for circular polarization, since the field magnitude is then constant in time. Experimentally, however, the SHG efficiency does not depend on the pump polarization state within our accuracy (Fig.~\ref{experimental_data}(c)), which is not captured by the idealized model and may be related to the local in-plane inhomogeneity of the films. A full description of the temporal evolution of the electron temperature lies beyond the scope of the present work.

\begin{figure*}[t]
    \centering
    \includegraphics{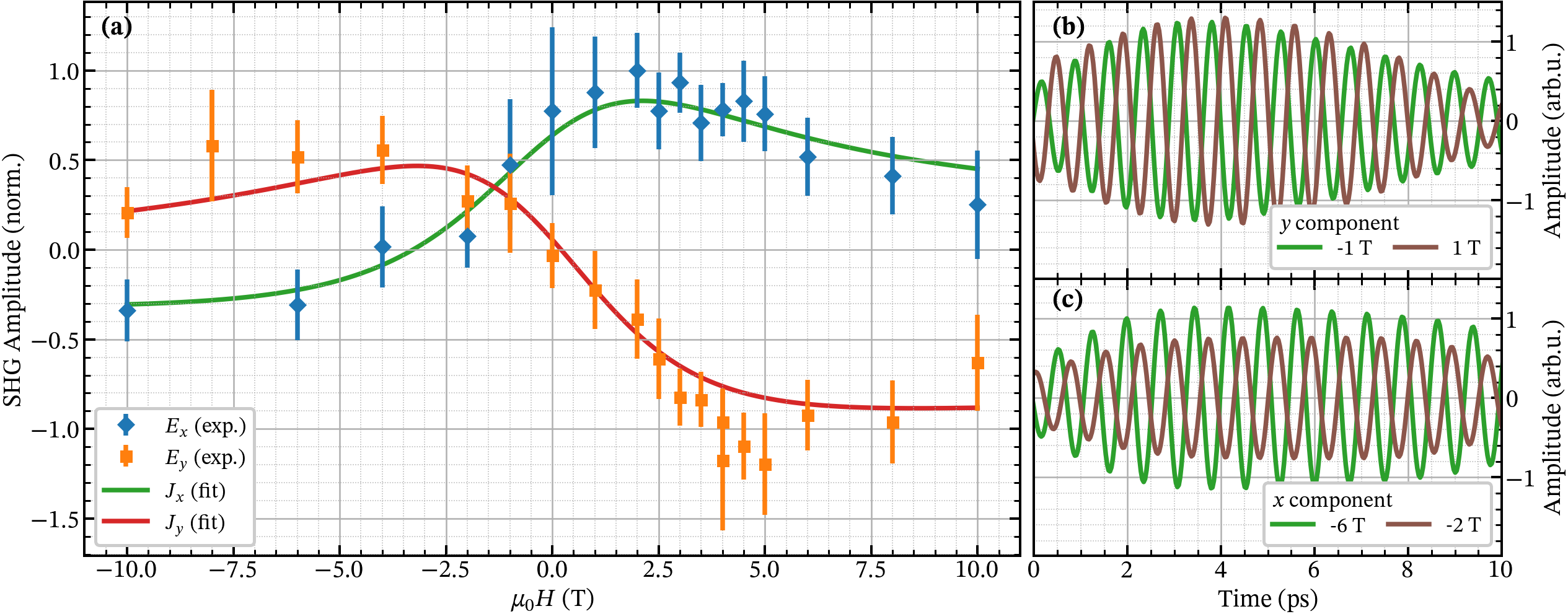}
    \caption{\textbf{(a)} The experimentally measured Fourier amplitudes of the \emph{x}- and \emph{y}- components of the SHG after phase unwrapping. Solid lines represent the fits plotted according to Eqs.~\ref{magnetic_model_a}~and~\ref{magnetic_model_b}. Data points are the average of n = 2 independent measurements. Error bars represent the standard deviation. \textbf{(b-c)} The digitally filtered waveform of the \emph{y}- and \emph{x}- components of measured SHG signal close to the phase flip field.}\label{magnetic}
\end{figure*}

\subsection*{Nernst contribution}
Naturally, it is anticipated that the application of an external magnetic field will alter the direction of the THz induced current through the Hall and Nernst effects, influencing the polarization state of emitted THz electric field. Furthermore, if the magnetic field is applied along the \emph{z}-axis \(\vec{B} = \left( 0,0,B_\text{z} \right)\), it affects only the currents in the \emph{xy}-plane. Hence, writing Ohm's law with thermoelectric and thermomagnetic contributions, one obtains~\cite{Solyom2009}
\begin{equation}
    \label{ohms_law}
    \vec{E} = \sigma^{- 1}\vec{J} + R_{H}\left\lbrack \vec{B} \times \vec{J} \right\rbrack + S\vec{\nabla}T + N\left\lbrack \vec{B} \times \vec{\nabla}T \right\rbrack,
\end{equation}
\noindent
where \(\vec{E}\) denotes the electric field present within the sample,
\(\vec{J}\) is the induced current, and
\(R_{H},S\text{, and }N\) are the Hall, Seebeck,
and Nernst coefficients, respectively. Noting that the THz pump beam is considerably smaller than the lateral dimension of the sample, no built-in electric field can be formed from charge accumulation at boundaries.  Since there is no external field at second harmonic frequency, the left side in Eq.~\ref{ohms_law} becomes \(\vec{E} = 0\). With this condition, the $J_{x,y}$-projections of the current can be derived, with the calculation details provided in Supplementary Note 6:
\begin{subequations}
    \label{magnetic_model}
    \begin{align}
        \label{magnetic_model_a}
        \begin{split}
            J_{x} =  - \sigma\Bigg( \frac{S + \mu NB_{z}^{2}}{1 + (\mu B_{z})^{2}} \nabla_{x} T
             & + \frac{(S\mu - N)B_{z}}{1 + (\mu B_{z})^{2}}  \nabla_{y} T \\
             & + S^a_{xy}(B_{z}) \nabla_{y} T\Bigg),
        \end{split} \\
        \begin{split}
            J_{y} =  - \sigma\Bigg(\frac{S + \mu NB_{z}^{2}}{1 + (\mu B_{z})^{2}} \nabla_{y} T
             & - \frac{(S\mu - N)B_{z}}{1 + (\mu B_{z})^{2}}  \nabla_{x} T \\
             & - S^a_{xy}(B_{z}) \nabla_{x} T\Bigg),
        \end{split}
        \label{magnetic_model_b}
    \end{align}
\end{subequations}
\noindent
where \(\mu = \sigma R_{H}\) represents the charge carrier mobility. In the presence of the magnetic field, the Dirac cone in \(\text{Cd}_{3}\text{As}_{2}\) can split into a pair of Weyl nodes, thereby creating nonzero Berry curvature in the material \cite{gorbarEngineeringWeylNodes2013}. This leads to an additional contribution to thermoelectric properties of the Dirac material \cite{lundgrenThermoelectricPropertiesWeyl2014}. In \(\text{Cd}_{3}\text{As}_{2}\), it leads to the anomalous Nernst effect, which was previously observed and described in \cite{liangAnomalousNernstEffect2017} and taken into account in the Eqs.~\ref{magnetic_model_a}~and~\ref{magnetic_model_b} as the off-diagonal term \( S^a_{xy}(B_{z}) = S^a\tanh(B_{z}/B_{0})\), where \(S^a\) represents the amplitude of the effect, and \(B_{0}\) is a critical field. A further estimation of the anomalous Nernst effect contribution is provided in Supplementary Note 7.

To test the theoretical model, two polarization components of the emitted current were measured while varying the external magnetic field $\mu_0 H$. Since Cd$_3$As$_2$ is nonmagnetic, $B_z = \mu_0 H$. The experiment reveals that in the absence of an applied magnetic field mainly \emph{x}-polarized SHG is observed, as shown in Fig.~\ref{magnetic}(a). Applying the external magnetic field affects the x and y-components of the current differently. It leads to the emergence of the \emph{y}-component, which undergoes a sign change in the vicinity of zero applied field. This phase flip is demonstrated by the time domain waveforms of the digitally filtered SHG responses at \(\pm 1\)~T, as shown in Fig.~\ref{magnetic}(b). The \emph{x-}component exhibits a strong asymmetry and is nearly zero when the external magnetic field reaches \(-3\) T. This field also corresponds to a phase flip, as shown in Fig.~\ref{magnetic}(c).

The presence of the phase flip was taken into account for plotting and fitting the \emph{x} and \emph{y} components of SHG response presented in Fig.~\ref{magnetic}(a). By conducting a simultaneous fit for both polarization components, a good agreement with the experimental data is observed, providing compelling evidence that the second
harmonic generation in \(\text{Cd}_{3}\text{As}_{2}\) indeed arises from thermoelectric and thermomagnetic effects. It is worth noting that despite the presence of a large number of variables in Eqs.~\ref{magnetic_model_a}~and~\ref{magnetic_model_b}, the charge carrier mobility \(\mu = \sigma R_{H} \approx 2300\text{ cm}^{2}/\text{(V s)}\) and the critical field \(B_{0} \approx 2.6\text{ T}\) are of the same order of magnitude as reported in  \cite{liangAnomalousNernstEffect2017, goyalThicknessDependenceQuantum2018}. 

\maketitle
\section*{Conclusion}

We have experimentally observed the generation of the second harmonic of the THz pump pulse in a film of \(\text{Cd}_{3}\text{As}_{2}\), which has a centrosymmetric crystal structure. The presence of film thickness gradients is attributed as the primary reason for breaking the inversion symmetry, thereby enabling the up-conversion process. The scaling of the second harmonic generation amplitude with the THz pump power and the angular dependence of the radiation pattern suggest that the SHG generation is induced by thermoelectric currents.
Furthermore, our phenomenological model implies that the generation process is nonperturbative and that the SHG polarization is determined by the direction of the film's thickness gradient. By applying an external magnetic field, the direction of the thermoelectric current is bent via the Nernst and Hall effects, thereby changing the polarization state of the SHG. The efficiency of the SHG under THz excitation is shown to exceed that of IR pumping by more than an order of magnitude. Our phenomenological model, which accounts for the Seebeck, Nernst, and Hall effects, demonstrates excellent qualitative agreement with the experimental data. This research highlights the critical importance of accounting for thickness inhomogeneity in thin films when investigating the mechanisms of nonlinear THz conversion.

\maketitle
\section*{Methods}
To detect the second THz harmonic of Cd$_3$As$_2$ in magnetic fields up to 10 T, we utilized a custom-engineered wet split-coil magnet from Oxford Instruments featuring dedicated optical access. The pump excitation was provided by the TELBE superradiant THz source (ELBE center), which delivered an accelerator-based beam centered at~0.7 THz with a 20\% bandwidth and a peak electric field of 100 kV/cm in free space. This was synchronized with a tabletop IR probe system delivering 40 fs pulses from a regenerative amplifier. To maintain sub-picosecond temporal accuracy, the amplifier oscillator was linked to the accelerator through a stabilized optical fiber link and a Coherent Inc. Synchrolock-AP for fast phase correction. Any residual "out-of-the-loop" timing drifts were continuously mitigated by monitoring the coherent diffraction radiation via spectral decoding and a mechanical delay stage. Finally, the time-domain data (as seen in Fig.~\ref{experimental_data}(a)) was acquired through electro-optical sampling~\cite{Wu1995} using a 2 mm thick ZnTe crystal.

The sample used in this work is a molecular beam epitaxy grown 90 nm thick thin film of \(\text{Cd}_{3}\text{As}_{2}\) on a mica substrate, with the growth direction along [112]. More details on sample properties are provided in~\cite{liuGatetunableQuantumOscillations2015, germanskiyEllipticityControlTerahertz2022,kovalevNonperturbativeTerahertzHighharmonic2020}.

\maketitle
\section*{Data availability}
The measured data that support the findings of this study are available in Zenodo database~\cite{germanskiyDataTerahertzSecond}.

\bibliography{library}

\begin{acknowledgments}
	We would especially like to thank Prof. Zhe~Wang for his inspiration to start this project, Jens~Koch for technical support. Parts of this research were carried out at ELBE at the Helmholtz-Zentrum Dresden-Rossendorf e.V., a member of the Helmholtz Association. We also would like to thank Mohammed~Bawatna and Atiqa~Arshad for their support at beamtimes.
	
\end{acknowledgments}

\maketitle
\section*{Author contribution}
P.H.M. van L. conceived the project; E.A.M. and P.H.M. van L. coordinated the project; S.K., J.-C.D., N.A., M.C., I.I., T.V.A.G. de O., A.P. set up the experiment at TELBE; S.G., C.R., S.K., J.-C.D., N.A., M.C., I.I., T.V.A.G. de O., A.P., P.P., A.R. conducted the experiments; Y.Y., F.X., C.Z. provided and characterized the sample; S.G. analysed and visualized the results, developed the theoretical framework; E.A.M., P.H.M. van L. and C.R. helped interpreting the results; S.G. wrote the initial draft in close collaboration with E.A.M.; All authors discussed the results and approved the final version of the manuscript.

\maketitle
\section*{Funding}
This work was financially supported by the Deutsche Forschungsgemeinschaft (DFG, German Research Foundation) - Project number 277146847 - CRC 1238. Faxian Xiu was supported by the National Natural Science Foundation of China (52225207, 52350001 and 11934005).

\section*{Competing interests}
The authors declare no competing interests.
\end{document}